\documentclass[11pt]{article}

\usepackage[margin=1in]{geometry}
\usepackage{amsmath,amssymb,amsthm,mathtools}
\usepackage{booktabs,graphicx}
\usepackage{enumitem}
\usepackage{microtype}
\usepackage[hidelinks]{hyperref}
\usepackage{xcolor}
\numberwithin{equation}{section}

\theoremstyle{plain}
\newtheorem{theorem}{Theorem}[section]
\newtheorem{proposition}[theorem]{Proposition}
\newtheorem{lemma}[theorem]{Lemma}

\theoremstyle{definition}

\theoremstyle{remark}
\newtheorem{remark}[theorem]{Remark}

\newcommand{\Sin}{S_{\mathrm{in}}}
\newcommand{\avg}[1]{\left\langle #1\right\rangle}
\newcommand{\eps}{\varepsilon}
\newcommand{\E}{\mathcal E}
\newcommand{\R}{\mathbb R}
\newcommand{\Cov}{\operatorname{Cov}}
\newcommand{\ds}{\displaystyle}

\title{A Counterexample to Competitive Exclusion\\ in a Chemostat with Unequal Removal Rates}
\author{Junping Shi\textsuperscript{1}\footnote{Corresponding Author. Email: jxshix@wm.edu}, \;\;  Yixiang Wu\textsuperscript{2}\\
{\small \textsuperscript{1}Department of Mathematics, William \& Mary, Williamsburg, VA 23187-8795, USA.  }\\
{\small \textsuperscript{2}Department of Mathematics, Middle Tennessee State University,}\\
\ \ {\small Murfreesboro, TN 37132, USA.  }}
\date{}

\begin{document}
\maketitle

\begin{abstract}
In a constant-yield chemostat, several microbial species compete for a single limiting nutrient. A long-standing conjecture asserts that, for strictly increasing growth functions and arbitrary species-dependent removal rates, the species with the lowest break-even concentration excludes all the others, provided that this concentration is unique and below the input concentration. We disprove the conjecture for two species. We construct strictly increasing $C^1$ growth functions with $0<\lambda_1<\lambda_2<\Sin$ and removal rates $d_1=2d_2$ for which the substrate and both populations remain strictly positive along a nonconstant periodic solution. A singular rescaling yields a conservative nonlinear oscillator in the limit. A positive covariance along its small periodic orbits allows the second species to offset the energy lost to dilution and consumption by the first species. We use the implicit function theorem to determine the return time and to solve the two remaining return conditions. Numerical computations suggest that the resulting orbits are of saddle type. Their existence alone disproves the conjectured convergence for all positive initial data.
\end{abstract}

\medskip
\noindent\textbf{Keywords:} chemostat; competitive exclusion; removal rates; periodic solutions; coexistence; implicit function theorem.

\smallskip
\noindent\textbf{MSC 2020:} 92D25, 34C25, 34E10, 92D40.


\section{Introduction}\label{sec:intro}

A \emph{chemostat} is a device for growing microorganisms in continuous culture \cite{SmithWaltman1995}. Fresh medium containing a single limiting nutrient (the \emph{substrate}) at concentration $\Sin$ enters a well-mixed vessel at a constant rate. Culture leaves at the same rate, keeping the volume constant. Within the vessel, $n$ microbial species compete for the substrate.

Let $S(t)$ denote the substrate concentration in the vessel at time $t$ and let $x_i(t)$ denote the concentration of species $i$. The \emph{constant-yield chemostat model} with species-dependent removal rates is
\begin{equation}\label{eq:general}
\begin{cases}
\ds \dot S = D(\Sin-S)-\sum_{i=1}^n f_i(S)\,x_i, &\\
\dot x_i = \bigl(f_i(S)-d_i\bigr)\,x_i,\qquad &  i=1,\ldots,n.
\end{cases}
\end{equation}
Here $D>0$ is the \emph{dilution rate}, $f_i(S)$ is the \emph{per capita growth rate} of species~$i$, and $d_i>0$ is its \emph{removal rate}. We have rescaled the population variables so that all yield coefficients are equal to one.

We assume throughout that $D,\Sin,d_i>0$ and that each $f_i:[0,\infty)\to[0,\infty)$ is continuously differentiable and satisfies
\begin{equation}\label{eq:monotone}
f_i(0)=0,\qquad f_i'(S)>0\quad\text{for all } S>0.
\end{equation}
The \emph{break-even concentration} of species~$i$ is the substrate concentration $\lambda_i>0$ at which $f_i(\lambda_i)=d_i$, provided such a concentration exists. Strict monotonicity guarantees uniqueness. At a fixed substrate concentration $S$, species~$i$ grows exponentially if $S>\lambda_i$ and decays exponentially if $S<\lambda_i$.

The \emph{competitive exclusion principle} \cite{ArmstrongMcGehee1980,Hardin1960} states, informally, that when several species compete for a single limiting resource, at most one of them survives in the long run. In the chemostat setting, the expected winner is the species that can live on the least substrate, namely the one with the smallest break-even concentration.

To state the conjecture precisely, assume that every $\lambda_i$ exists and, after relabeling the species, that
\begin{equation}\label{eq:ordering}
0<\lambda_1<\lambda_2\le\cdots\le\lambda_n,
\qquad \lambda_1<\Sin.
\end{equation}
The condition $\lambda_1<\Sin$ ensures that species~1 can grow on the incoming medium. Under these assumptions, the system \eqref{eq:general} has the equilibrium
\[
S=\lambda_1,\qquad x_1=\frac{D(\Sin-\lambda_1)}{d_1},\qquad x_i=0\quad(i\ge2),
\]
at which only species~1 survives. Indeed, at such an equilibrium, $x_1>0$ and $\dot x_1=0$ imply $S=\lambda_1$. The substrate equation then gives $D(\Sin-\lambda_1)=d_1x_1$.

\medskip\noindent\textbf{Open problem} (Hsu \cite[Open Problem~1]{Hsu2005}, see also \cite{DeLeenheerLiSmith2003,SariMazenc2011,AIM334}). \emph{Under \eqref{eq:monotone} and \eqref{eq:ordering}, does every solution of \eqref{eq:general} with $S(0)\ge0$ and $x_i(0)>0$ for all $i$ satisfy}
\begin{equation}\label{eq:conjecture}
S(t)\longrightarrow\lambda_1,\qquad
x_1(t)\longrightarrow\frac{D(\Sin-\lambda_1)}{d_1},\qquad
x_i(t)\longrightarrow0\quad (i\ge2)
\qquad\text{as } t\to\infty\,?
\end{equation}

Several important cases have affirmative answers. When $d_i=D$ for all $i$, the total mass $S+\sum_i x_i$ converges to $\Sin$, reducing the dimension of the limiting system. Early results for this case include \cite{ArmstrongMcGehee1980,ButlerWolkowicz1985,HsuHubbellWaltman1977}. For Michaelis--Menten (Monod) growth functions, Hsu \cite{Hsu1978} proved global convergence by a Lyapunov argument that allows unequal removal rates. Wolkowicz and Lu \cite{WolkowiczLu1992} treated more general growth functions under additional inequalities. Li \cite{Li1999} related the allowable variation in removal rates relative to the dilution rate to the gap between the two lowest break-even concentrations or to the form of the growth functions. De Leenheer, Li and Smith \cite[Table~1]{DeLeenheerLiSmith2003} compared the hypotheses of these results and explicitly asked whether monotonicity alone suffices when the removal rates are unrestricted.

Related chemostat models involve other interactions between populations. Kuang \cite{Kuang1989} studied the location and uniqueness of limit cycles in a planar predator--prey system derived from a chemostat food chain. Li, Kuang and Smith \cite{LiKuangSmith1999} studied competition between plasmid-bearing and plasmid-free microorganisms with distinct removal rates. In \eqref{eq:general}, the species interact solely through consumption of a common substrate, and the yields are constant.

We show that the answer to the open problem is negative even for two species.

\begin{theorem}[Main result]\label{thm:main}
There exist positive constants $D,\Sin,d_1,d_2$ with $d_1=2d_2$, and continuously differentiable growth functions $f_1,f_2:[0,\infty)\to[0,\infty)$ satisfying \eqref{eq:monotone}, such that the break-even concentrations satisfy
\begin{equation*}
0<\lambda_1<\lambda_2<\Sin
\end{equation*}
and the system
\begin{equation}\label{eq:chemostat}
\begin{cases}
\dot S=D(\Sin-S)-f_1(S)x_1-f_2(S)x_2, &\\
\dot x_1=(f_1(S)-d_1)x_1, &\\
\dot x_2=(f_2(S)-d_2)x_2 &
\end{cases}
\end{equation}
has a nonconstant periodic solution with $S(t)>0$, $x_1(t)>0$ and $x_2(t)>0$ for all $t\in\R$. In particular, the convergence \eqref{eq:conjecture} fails for this solution, so the conjecture is false in general.
\end{theorem}

The conjecture concerns every solution with positive initial data. A single positive periodic orbit therefore suffices to disprove it, regardless of its stability. In particular, the minimum of $x_2$ over one period is strictly positive.

We outline the construction in four steps.

\paragraph{Step 1. A conservative oscillator.} After a change of variables, the equations for the substrate and the first species reduce at leading order to a Hamiltonian ODE system $\dot u=1-e^{v}$, $\dot v=u$. Here $u=S-1$ measures the deviation of the substrate concentration from $\lambda_1=1$, and $v=\log(d_1x_1)$ is the logarithm of the rescaled biomass of species~1. This system conserves the energy $\E(u,v)=\tfrac12u^2+e^v-v-1$. Its small positive energy levels are periodic orbits surrounding the origin.

\paragraph{Step 2. The energy balance.} For a small parameter $\eps>0$, the leading change in energy over one oscillation is
$-\eps\bigl(\kappa A+\alpha B+J\bigr)$. Dilution and consumption by species~1 contribute the positive terms $\kappa A$ and $\alpha B$ inside the parentheses. Both effects decrease the energy. For the leading change to vanish, the contribution $J$ from species~2 must be negative.

\paragraph{Step 3. The role of species~2.} Near $S=1$ we prescribe the net growth rate $f_2(S)-d_2=\eta(u+u^2-\mu)$. Since $\dot v=u$, the mean of $u$ over a period is zero. The biomass of species~2 returns to its initial value precisely when $\avg{u+u^2-\mu}=0\iff\mu=\avg{u^2}>0$. Thus fluctuations in substrate concentration allow species~2 to persist even though its break-even concentration exceeds the mean substrate concentration $\lambda_1=1$. The asymmetry of the limiting oscillation gives a positive covariance between $v$ and $u^2$ for small amplitudes (Lemma~\ref{lem:covariance}). This sign implies $J<0$ for sufficiently small $\eta>0$ (Lemma~\ref{lem:J}).

\paragraph{Step 4. Persistence of the orbit.} We follow the perturbed solution to its next downward crossing of the plane $u=0$. We then adjust $\kappa$ and $\mu$ so that both the energy and the biomass of species~2 return to their initial values. Two applications of the implicit function theorem give the crossing time and the required parameter values.

\vspace{0.1in}

Section~\ref{sec:prelim} collects preliminary results. Sections~\ref{sec:oscillator} and~\ref{sec:profile} establish the covariance estimate and construct a periodic profile for species~2. In Sections~\ref{sec:embedding}--\ref{sec:verification} we embed the oscillator in the chemostat, prove persistence of the periodic solution and complete the proof of Theorem~\ref{thm:main}. Section~\ref{sec:numerics} illustrates the construction numerically and examines orbital stability. Section~\ref{sec:discussion} discusses the mechanism and remaining questions.

\section{Preliminaries}\label{sec:prelim}

For a function $h$ that is periodic with period $T>0$, we write
\[
\avg{h}=\frac1T\int_0^T h(t)\,dt
\]
for its time average over one period.

We write $r(a)=O(a^k)$ as $a\to0^+$ if $|r(a)|\le Ca^k$ for some $C>0$ and all sufficiently small $a>0$. The bounds are uniform in any angle or time variable that appears in the expression. The constants may depend on parameters already fixed. We use the same convention for expansions in other variables, with absolute values for two-sided limits.

For the following standard result on ordinary differential equations, see \cite[Chapters~II and~V]{Hartman2002}.

\begin{lemma}[Existence, uniqueness and smooth dependence]\label{fact:ode}
Let $X:\R^m\times\R^k\to\R^m$ be smooth, and consider
\begin{equation}\label{eq:abstractode}
\dot y=X(y,p),\qquad y(0)=y_0,
\end{equation}
where $p\in\R^k$ is a parameter.
\begin{enumerate}[label=(\alph*),leftmargin=2em]
\item For every $p$, problem \eqref{eq:abstractode} has a unique maximal solution $t\mapsto y(t;p)$.
\item Suppose that for $p=p_0$ the solution exists on an interval $[0,t_1]$. Then there is an open neighborhood $P$ of $p_0$ such that, for every $p\in P$, the solution $y(t;p)$ exists on $[0,t_1]$. Moreover, the map $(t,p)\mapsto y(t;p)$ is smooth on an open set containing $[0,t_1]\times P$.
\end{enumerate}
The same holds when $X$ is only $C^1$, with ``smooth'' replaced by ``$C^1$''.
\end{lemma}

\begin{lemma}[Implicit function theorem, cf.\ \cite{Rudin1976}]\label{fact:ift}
Let $U\subset\R^k\times\R^m$ be open, let $\Psi:U\to\R^m$ be smooth, and let $(x_0,y_0)\in U$ satisfy $\Psi(x_0,y_0)=0$. Assume that the $m\times m$ matrix $D_y\Psi(x_0,y_0)$ of partial derivatives with respect to $y$ is invertible. Then there are open sets $X_0\ni x_0$ and $W_0\ni(x_0,y_0)$, and a smooth map $\hat y:X_0\to\R^m$ with $\hat y(x_0)=y_0$, such that for all $x\in X_0$
\[
(x,\hat y(x))\in W_0,\qquad \Psi(x,\hat y(x))=0,
\]
and $(x,\hat y(x))$ is the only zero of $\Psi$ in $W_0$ with first component $x$.
\end{lemma}

The next lemma is the basic tool for producing periodic solutions of autonomous systems, that is, systems whose right-hand side does not depend explicitly on $t$.

\begin{lemma}[Return implies periodicity]\label{lem:periodic}
Let $X:\R^m\to\R^m$ be $C^1$ and let $y(t)$ be a solution of $\dot y=X(y)$ defined on $[0,\tau]$, where $\tau>0$. If $y(\tau)=y(0)$, then $y$ extends to a solution defined on all of $\R$ that satisfies $y(t+\tau)=y(t)$ for all $t$.
\end{lemma}

\begin{proof}
Define $Y:\R\to\R^m$ by $Y(t)=y(t-k\tau)$, where $k$ is the integer with $t-k\tau\in[0,\tau)$. On each interval $[k\tau,(k+1)\tau)$, the function $Y$ is a time-shift of $y$. Because the system is autonomous, a time-shift of a solution is again a solution, so $Y$ solves the equation on each such interval. At the junction points $t=k\tau$, $Y$ is continuous because $y(\tau)=y(0)$. Its one-sided derivatives there are $X(y(\tau))$ and $X(y(0))$, which are equal. Hence $Y$ is a $C^1$ solution on $\R$, and it is $\tau$-periodic by construction. By uniqueness (Lemma~\ref{fact:ode}(a)), $Y$ coincides with the maximal solution through $y(0)$.
\end{proof}

\section{A conservative oscillator and its covariance}\label{sec:oscillator}

Consider the planar system
\begin{equation}\label{eq:oscillator}
\dot u=1-e^v,\qquad \dot v=u,
\end{equation}
and define the \emph{potential} and the \emph{energy}
\begin{equation}\label{eq:energy}
V(v)=e^v-v-1,\qquad \E(u,v)=\frac{u^2}{2}+V(v).
\end{equation}

\begin{lemma}[Properties of the energy]\label{lem:energy}
\leavevmode
\begin{enumerate}[label=(\alph*),leftmargin=2em]
\item $\E$ is constant along every solution of \eqref{eq:oscillator}.
\item $V(0)=0$, $V'(v)=e^v-1$ and $V''(v)=e^v>0$. Hence $V$ is strictly convex, $V(v)>0$ for $v\ne0$, and $V$ is strictly increasing on $[0,\infty)$ and strictly decreasing on $(-\infty,0]$.
\item The only equilibrium of \eqref{eq:oscillator} is $(0,0)$, where $\E=0$.
\end{enumerate}
\end{lemma}

\begin{proof}
(a) By the chain rule, along a solution,
\[
\frac{d}{dt}\E(u,v)=u\dot u+V'(v)\dot v=u(1-e^v)+(e^v-1)u=0.
\]
(b) These are direct computations. Since $V'(0)=0$ and $V''>0$, $V'$ is negative for $v<0$ and positive for $v>0$, which gives the monotonicity claims and $V(v)>V(0)=0$ for $v\ne0$.
(c) An equilibrium requires $u=0$ and $e^v=1$, that is, $v=0$.
\end{proof}

By Lemma~\ref{lem:energy}, solutions lie on level sets of $\E$. To parametrize the small positive energy levels and compute time averages along them, we introduce a coordinate $w$ that makes the potential quadratic.

\begin{lemma}[Normalizing coordinate]\label{lem:w}
Define
\[
q(v)=\sqrt{\frac{2V(v)}{v^2}}\quad (v\ne0),\qquad q(0)=1,\qquad\text{and}\qquad w(v)=v\,q(v).
\]
The following properties hold.
\begin{enumerate}[label=(\alph*),leftmargin=2em]
\item $q$ and $w$ are real-analytic near $v=0$, and $w^2(v)=2V(v)$.
\item $w(v)=v+\dfrac{v^2}{6}+O(v^3)$ as $v\to0$.
\item There is $r_0>0$ such that $w$ has an analytic inverse $\phi:(-r_0,r_0)\to\R$ with $\phi(0)=0$ and $\phi'(s)>0$ on $(-r_0,r_0)$. Moreover,
\begin{equation}\label{eq:phiexp}
\phi(s)=s-\frac{s^2}{6}+O(s^3),\qquad
\phi'(s)=1-\frac s3+O(s^2),\qquad
\phi(s)\phi'(s)=s-\frac{s^2}{2}+O(s^3).
\end{equation}
\item For all $s\in(-r_0,r_0)$,
\begin{equation}\label{eq:phiidentity}
s^2=2V(\phi(s))\qquad\text{and}\qquad s=\bigl(e^{\phi(s)}-1\bigr)\,\phi'(s).
\end{equation}
\end{enumerate}
\end{lemma}

\begin{proof}
(a) The Taylor series of the exponential gives
\[
\frac{2V(v)}{v^2}=\frac{2}{v^2}\Bigl(\frac{v^2}{2}+\frac{v^3}{6}+\frac{v^4}{24}+\cdots\Bigr)
=1+\frac v3+\frac{v^2}{12}+\cdots.
\]
This is a convergent power series with value $1$ at $v=0$, so it is analytic and positive near $0$. Its square root $q$ is therefore analytic near $0$, and so is $w=vq$. Finally, $w^2=v^2q^2=2V$.

(b) Write $2V(v)/v^2=1+x$ with $x=v/3+O(v^2)$. Since $\sqrt{1+x}=1+x/2+O(x^2)$, we get $q(v)=\sqrt{2V(v)/v^2}=1+v/6+O(v^2)$. Multiplying it by $v$ gives (b).

(c) Since $w'(0)=q(0)=1\ne0$, the inverse function theorem gives an analytic inverse $\phi$ near $0$ with $\phi(0)=0$ and $\phi'(0)=1$. By continuity we may choose $r_0$ so small that $\phi'>0$ on $(-r_0,r_0)$. To find the expansion of $\phi$, set $v=\phi(s)$, so that $s=v+v^2/6+O(v^3)$ by (b). In particular $v=s+O(s^2)$, hence $v^2=s^2+O(s^3)$ and
\[
\phi(s)=v=s-\frac{v^2}{6}+O(v^3)=s-\frac{s^2}{6}+O(s^3).
\]
Since $\phi$ is analytic, its power series may be differentiated term by term, which gives $\phi'(s)=1-s/3+O(s^2)$. Multiplying the two expansions,
\[
\phi(s)\phi'(s)=\Bigl(s-\frac{s^2}{6}\Bigr)\Bigl(1-\frac s3\Bigr)+O(s^3)=s-\frac{s^2}{3}-\frac{s^2}{6}+O(s^3)=s-\frac{s^2}{2}+O(s^3).
\]

(d) The first identity follows from (a) with $v=\phi(s)$, because $w(\phi(s))=s$. Differentiating it with respect to $s$ gives $2s=2V'(\phi(s))\phi'(s)=2(e^{\phi(s)}-1)\phi'(s)$.
\end{proof}

\begin{remark}
In the coordinates $(u,w)$ the energy is $\E=\tfrac12(u^2+w^2)$, so its positive level sets are circles.
\end{remark}

Fix $a$ with $0<a<r_0$. Since $\phi'$ is continuous and positive on the compact interval $[-a,a]$, there are constants $0<c_1\le c_2$ with
\begin{equation}\label{eq:phibounds}
c_1\le\phi'(s)\le c_2\qquad(|s|\le a).
\end{equation}

\begin{lemma}[Explicit periodic solution]\label{lem:orbit}
Let $\theta(t)$ be the solution of
\begin{equation}\label{eq:thetaode}
\dot\theta=\frac{1}{\phi'(a\cos\theta)},\qquad\theta(0)=0,
\end{equation}
and set
\begin{equation}\label{eq:orbit}
u_0(t)=-a\sin\theta(t),\qquad v_0(t)=\phi\bigl(a\cos\theta(t)\bigr).
\end{equation}
Then the following hold.
\begin{enumerate}[label=(\alph*),leftmargin=2em]
\item $\theta$ is defined on all of $\R$ and strictly increasing, and $(u_0,v_0)$ solves \eqref{eq:oscillator}.
\item The solution starts at
\begin{equation}\label{eq:phase}
u_0(0)=0,\qquad v_0(0)=v_+:=\phi(a)>0,\qquad\text{where } V(v_+)=\frac{a^2}{2}.
\end{equation}
\item Let
\begin{equation}\label{eq:period}
T=\int_0^{2\pi}\phi'(a\cos\vartheta)\,d\vartheta>0.
\end{equation}
Then $\theta(t+T)=\theta(t)+2\pi$ for all $t$. Consequently $u_0$ and $v_0$ are $T$-periodic, and $T$ is their minimal period.
\item For every continuous function $h:\R^2\to\R$,
\begin{equation}\label{eq:changeofvar}
\int_0^T h\bigl(u_0(t),v_0(t)\bigr)\,dt=\int_0^{2\pi}h\bigl(-a\sin\vartheta,\ \phi(a\cos\vartheta)\bigr)\,\phi'(a\cos\vartheta)\,d\vartheta.
\end{equation}
\item $\E(u_0(t),v_0(t))=a^2/2$ and $|u_0(t)|\le a$ for all $t$.
\end{enumerate}
\end{lemma}

\begin{proof}
(a) The right-hand side of \eqref{eq:thetaode} is a smooth function of $\theta$ that lies between $1/c_2$ and $1/c_1$ by \eqref{eq:phibounds}. A solution of a scalar equation with bounded right-hand side cannot blow up in finite time, so $\theta$ exists for all $t\in\R$. Since $\dot\theta\ge1/c_2>0$, $\theta$ is strictly increasing.

We check that $(u_0,v_0)$ solves \eqref{eq:oscillator}. Write $s=a\cos\theta$. Using the chain rule and \eqref{eq:thetaode},
\[
\dot v_0=\phi'(s)\cdot(-a\sin\theta)\,\dot\theta=-a\sin\theta=u_0.
\]
Using the second identity in \eqref{eq:phiidentity},
\[
\dot u_0=-a\cos\theta\,\dot\theta=-\frac{s}{\phi'(s)}=-\bigl(e^{\phi(s)}-1\bigr)=1-e^{v_0}.
\]

(b) At $t=0$ we have $\theta=0$, so $u_0(0)=0$ and $v_0(0)=\phi(a)$. Since $\phi(0)=0$ and $\phi$ is strictly increasing, $\phi(a)>0$. By the first identity in \eqref{eq:phiidentity}, $V(\phi(a))=a^2/2$.

(c) The function $\theta$ is a strictly increasing bijection of $\R$ onto $\R$ (it is unbounded in both directions because $\dot\theta\ge1/c_2$). Rewriting \eqref{eq:thetaode} as $dt=\phi'(a\cos\theta)\,d\theta$, we find that the time needed for $\theta$ to increase from $\theta_1$ to $\theta_1+2\pi$ is
\[
\int_{\theta_1}^{\theta_1+2\pi}\phi'(a\cos\vartheta)\,d\vartheta=T,
\]
where the integral does not depend on $\theta_1$ because the integrand is $2\pi$-periodic. Hence $\theta(t+T)=\theta(t)+2\pi$, and therefore $u_0(t+T)=u_0(t)$ and $v_0(t+T)=v_0(t)$.

Since $\theta$ is strictly increasing with $\theta(0)=0$ and $\theta(T)=2\pi$, we have $0<\theta(t)<2\pi$ for all $0<t<T$. Since $\phi$ is injective, the map $\theta\mapsto(-a\sin\theta,\phi(a\cos\theta))$ takes the value $(0,v_+)$ only when $\theta\in2\pi\mathbb Z$. Thus the solution does not return to its starting point before time $T$, so $T$ is the minimal period.

(d) This is the substitution $\vartheta=\theta(t)$, for which $d\vartheta=\dot\theta\,dt$, that is, $dt=\phi'(a\cos\vartheta)\,d\vartheta$. As $t$ runs from $0$ to $T$, $\vartheta$ runs from $0$ to $2\pi$.

(e) By the first identity in \eqref{eq:phiidentity}, $V(v_0)=\tfrac12a^2\cos^2\theta$, and $\tfrac12u_0^2=\tfrac12a^2\sin^2\theta$. Adding gives $\E=a^2/2$. Clearly $|u_0|=a|\sin\theta|\le a$.
\end{proof}

\begin{figure}[htbp]
    \centering
    \includegraphics[width=.8\linewidth]{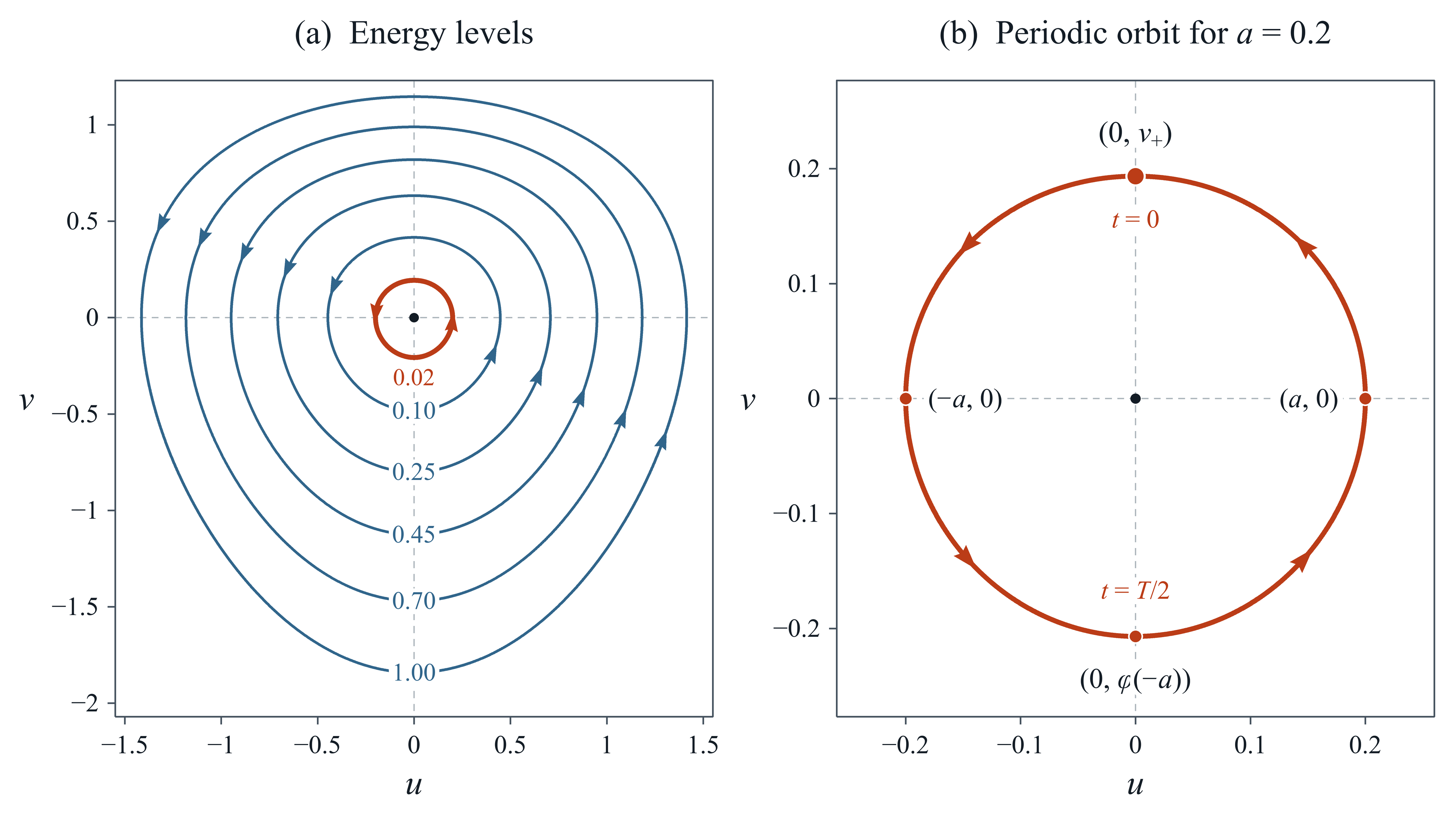}
    \caption{Phase portrait of \eqref{eq:oscillator}. (a) The numbers on the curves give the energy $\E$. (b) The highlighted orbit for $a=0.2$ and $\E=0.02$ starts at $(0,v_+)$ and moves counterclockwise.}
    \label{fig:1}
\end{figure}

\begin{remark}
For each $a>0$, the strict convexity of $V$ and the limits $V(v)\to\infty$ as $v\to\pm\infty$ imply that $\{\E=a^2/2\}$ is a closed curve surrounding the origin. The parametrization in Lemma~\ref{lem:orbit} suffices for the small orbits used below. Figure~\ref{fig:1} illustrates the level curves and the direction of motion.
\end{remark}

For later use, define
\begin{equation}\label{eq:M}
M=\avg{u_0^2}=\frac1T\int_0^Tu_0^2(t)\,dt.
\end{equation}
Since $u_0$ is continuous, is not identically zero and satisfies $|u_0|\le a$, we have $0<M\le a^2$. We also need two identities.

\begin{lemma}[Two zero averages]\label{lem:zeroavg}
$\displaystyle\int_0^Tu_0(t)\,dt=0$ and $\displaystyle\int_0^Tu_0(t)v_0(t)\,dt=0$.
\end{lemma}

\begin{proof}
Since $\dot v_0=u_0$ and $v_0$ is $T$-periodic, $\int_0^Tu_0\,dt=v_0(T)-v_0(0)=0$ and $\int_0^Tu_0v_0\,dt=\int_0^T v_0\dot v_0\,dt=\tfrac12\bigl(v_0^2(T)-v_0^2(0)\bigr)=0$.
\end{proof}

The next lemma gives the key estimate in the construction. We define the covariance with respect to time averaging by
\[
\Cov(v_0,u_0^2)=\avg{v_0u_0^2}-\avg{v_0}\avg{u_0^2}.
\]

\begin{lemma}[Positive covariance]\label{lem:covariance}
As $a\to0$,
\begin{equation}\label{eq:covariance}
\avg{v_0}=-\frac{a^2}{4}+O(a^3),\qquad
\avg{u_0^2}=\frac{a^2}{2}+O(a^4),\qquad
\avg{v_0u_0^2}=-\frac{a^4}{16}+O(a^5),
\end{equation}
and consequently
\begin{equation}\label{eq:covariance2}
\Cov(v_0,u_0^2)=\frac{a^4}{16}+O(a^5).
\end{equation}
In particular, $\Cov(v_0,u_0^2)>0$ for all sufficiently small $a>0$.
\end{lemma}

\begin{proof}
\emph{Step 1. Remainder bounds.} By \eqref{eq:phiexp} and the definition of $O(\cdot)$, there are constants $C>0$ and $0<r_1<r_0$ such that, for $|s|\le r_1$,
\begin{equation}\label{eq:remainders}
\Bigl|\phi'(s)-1+\frac s3\Bigr|\le Cs^2,\qquad
\Bigl|\phi(s)\phi'(s)-s+\frac{s^2}{2}\Bigr|\le C|s|^3.
\end{equation}
We assume from now on that $a\le r_1$. We apply \eqref{eq:remainders} with $s=a\cos\vartheta$, for which $|s|\le a$. The resulting bounds $Ca^2$ and $Ca^3$ do not depend on $\vartheta$, so the remainders are uniform in $\vartheta$. Below we integrate them over $[0,2\pi]$, which multiplies the bounds by at most $2\pi$.

\emph{Step 2. The period.} By \eqref{eq:period}, \eqref{eq:remainders} and $\int_0^{2\pi}\cos\vartheta\,d\vartheta=0$,
\[
T=\int_0^{2\pi}\Bigl(1-\frac{a\cos\vartheta}{3}\Bigr)d\vartheta+O(a^2)=2\pi+O(a^2).
\]
Hence
\begin{equation}\label{eq:Tinverse}
\frac1T=\frac{1}{2\pi}\bigl(1+O(a^2)\bigr).
\end{equation}

\emph{Step 3. The average of $v_0$.} Apply \eqref{eq:changeofvar} with $h(u,v)=v$:
\[
\int_0^Tv_0\,dt=\int_0^{2\pi}\phi(a\cos\vartheta)\phi'(a\cos\vartheta)\,d\vartheta
=\int_0^{2\pi}\Bigl(a\cos\vartheta-\frac{a^2}{2}\cos^2\vartheta\Bigr)d\vartheta+O(a^3).
\]
Using $\int_0^{2\pi}\cos\vartheta\,d\vartheta=0$ and $\int_0^{2\pi}\cos^2\vartheta\,d\vartheta=\pi$, this equals $-\pi a^2/2+O(a^3)$. Multiplying by \eqref{eq:Tinverse} gives
\[
\avg{v_0}=\frac{1}{2\pi}\bigl(1+O(a^2)\bigr)\Bigl(-\frac{\pi a^2}{2}+O(a^3)\Bigr)=-\frac{a^2}{4}+O(a^3).
\]

\emph{Step 4. The average of $u_0^2$.} Apply \eqref{eq:changeofvar} with $h(u,v)=u^2$:
\[
\int_0^Tu_0^2\,dt=a^2\int_0^{2\pi}\sin^2\vartheta\,\phi'(a\cos\vartheta)\,d\vartheta
=a^2\int_0^{2\pi}\sin^2\vartheta\Bigl(1-\frac{a\cos\vartheta}{3}\Bigr)d\vartheta+O(a^4).
\]
Using $\int_0^{2\pi}\sin^2\vartheta\,d\vartheta=\pi$ and $\int_0^{2\pi}\sin^2\vartheta\cos\vartheta\,d\vartheta=0$, this equals $\pi a^2+O(a^4)$. Multiplying by \eqref{eq:Tinverse} gives $\avg{u_0^2}=a^2/2+O(a^4)$.

\emph{Step 5. The average of $v_0u_0^2$.} Apply \eqref{eq:changeofvar} with $h(u,v)=vu^2$:
\[
\int_0^Tv_0u_0^2\,dt=a^2\int_0^{2\pi}\sin^2\vartheta\,\phi(a\cos\vartheta)\phi'(a\cos\vartheta)\,d\vartheta
=a^2\int_0^{2\pi}\sin^2\vartheta\Bigl(a\cos\vartheta-\frac{a^2}{2}\cos^2\vartheta\Bigr)d\vartheta+O(a^5).
\]
Using $\int_0^{2\pi}\sin^2\vartheta\cos\vartheta\,d\vartheta=0$ and $\int_0^{2\pi}\sin^2\vartheta\cos^2\vartheta\,d\vartheta=\pi/4$, this equals $-\pi a^4/8+O(a^5)$. Multiplying by \eqref{eq:Tinverse} gives $\avg{v_0u_0^2}=-a^4/16+O(a^5)$.

\emph{Step 6. The covariance.} By Steps 3 and 4,
\[
\avg{v_0}\avg{u_0^2}=\Bigl(-\frac{a^2}{4}+O(a^3)\Bigr)\Bigl(\frac{a^2}{2}+O(a^4)\Bigr)=-\frac{a^4}{8}+O(a^5).
\]
Combining this with Step 5,
\[
\Cov(v_0,u_0^2)=-\frac{a^4}{16}+\frac{a^4}{8}+O(a^5)=\frac{a^4}{16}+O(a^5).
\]
Since $a^4/16$ dominates the $O(a^5)$ remainder for small $a$, the covariance is positive for all sufficiently small $a>0$.
\end{proof}

\begin{remark}[Interpretation]
To leading order, the orbit is a circle traversed at constant speed, and the covariance vanishes. The potential satisfies $V(v)>V(-v)$ for $v>0$, so the orbit extends farther below the $u$-axis than above it. The second-order terms in \eqref{eq:phiexp} capture the effect of this asymmetry on the time averages.
\end{remark}

\subsection*{Choice of \texorpdfstring{$a$}{a}}

From now on we fix $a$ with
\begin{equation}\label{eq:achoice}
0<a<\min\Bigl\{r_1,\ \frac18\Bigr\}
\end{equation}
and so small that $\Cov(v_0,u_0^2)>0$. This fixes $u_0$, $v_0$, $v_+$, $T$ and $M$. In particular, by Lemma~\ref{lem:orbit}(e),
\begin{equation}\label{eq:u0bound}
|u_0(t)|\le a<\frac18\quad\text{for all }t,\qquad 0<M\le a^2<\frac1{64}.
\end{equation}

\section{A positive periodic profile for the second species}\label{sec:profile}

For parameters $\eta>0$ and $\mu\in\R$, define the polynomial
\begin{equation}\label{eq:g}
g_\mu(u)=\eta\,(u+u^2-\mu).
\end{equation}
This function will be the growth rate of species~2 minus its removal rate, written in the variable $u=S-1$. Its derivative is $g_\mu'(u)=\eta(1+2u)$, so
\begin{equation}\label{eq:gincreasing}
g_\mu'(u)\ge\frac{\eta}{2}>0\qquad\text{for } u\ge-\frac14.
\end{equation}
In particular, $g_\mu$ is strictly increasing on $[-1/4,1/4]$.

Along the periodic orbit $(u_0(t),v_0(t))$ specified in Lemma~\ref{lem:orbit}, consider the linear scalar equation
\begin{equation}\label{eq:zlinear}
\dot z=g_\mu\bigl(u_0(t)\bigr)\,z,\qquad z(0)=1.
\end{equation}
Its unique solution is
\begin{equation}\label{eq:z0mu}
z_{0,\mu}(t)=\exp\Bigl(\int_0^t g_\mu\bigl(u_0(s)\bigr)\,ds\Bigr)>0.
\end{equation}
When $\mu=M$, we write
\begin{equation}\label{eq:z}
z_\eta(t)=z_{0,M}(t)=e^{\eta H(t)},\qquad
H(t)=\int_0^t\bigl(u_0(s)+u_0^2(s)-M\bigr)\,ds.
\end{equation}

\begin{lemma}\label{lem:Hperiodic}
$H$ is $T$-periodic, $H(0)=H(T)=0$, and $z_\eta$ is a strictly positive $T$-periodic function.
\end{lemma}

\begin{proof}
By Lemma~\ref{lem:zeroavg} and \eqref{eq:M}, $H(T)=\int_0^Tu_0\,dt+\int_0^Tu_0^2\,dt-TM=0+TM-TM=0$. Since the integrand of $H$ is $T$-periodic, $H(t+T)-H(t)=\int_t^{t+T}(u_0+u_0^2-M)\,ds=H(T)=0$. Hence $H$, and therefore $z_\eta=e^{\eta H}$, is $T$-periodic. Positivity is clear.
\end{proof}

Lemma~\ref{lem:Hperiodic} expresses the fact that, when $\mu=M$, the average growth rate $\avg{g_M(u_0)}=\eta(\avg{u_0}+\avg{u_0^2}-M)$ of species~2 along the orbit is zero. The next quantity measures how species~2 feeds energy into the oscillation (see Section~\ref{sec:embedding}).

\begin{lemma}\label{lem:J}
For every sufficiently small $\eta>0$,
\begin{equation}\label{eq:J}
J:=\int_0^T u_0(t)\,z_\eta(t)\,dt<0.
\end{equation}
\end{lemma}

\begin{proof} The function $H$ does not depend on $\eta$. It is continuous and periodic, so $K:=\max_{t}|H(t)|<\infty$. For every real $x$, Taylor's theorem with the Lagrange remainder gives $|e^x-1-x|\le\tfrac12x^2e^{|x|}$. With $x=\eta H(t)$,
\[
\bigl|z_\eta(t)-1-\eta H(t)\bigr|\le\frac{\eta^2K^2}{2}e^{\eta K}\qquad\text{for all }t.
\]
Multiplying by $|u_0(t)|\le a$, integrating over $[0,T]$ and using $\int_0^Tu_0\,dt=0$ from Lemma~\ref{lem:zeroavg}, we obtain
\begin{equation}\label{eq:Jlinear}
\Bigl|J-\eta\int_0^Tu_0H\,dt\Bigr|\le\frac{aTK^2}{2}\,\eta^2e^{\eta K}.
\end{equation}

Since $u_0=\dot v_0$ and $\dot H=u_0+u_0^2-M$, integration by parts gives
\[
\int_0^Tu_0H\,dt=\bigl[v_0H\bigr]_0^T-\int_0^Tv_0\dot H\,dt
=-\int_0^Tv_0\bigl(u_0+u_0^2-M\bigr)\,dt.
\]
The boundary term vanishes because $H(0)=H(T)=0$. By Lemma~\ref{lem:zeroavg}, $\int_0^Tv_0u_0\,dt=0$. The remaining terms are $T\avg{v_0u_0^2}$ and $MT\avg{v_0}=T\avg{u_0^2}\avg{v_0}$. Therefore
\begin{equation}\label{eq:uH}
\int_0^Tu_0H\,dt=-T\bigl(\avg{v_0u_0^2}-\avg{v_0}\avg{u_0^2}\bigr)=-T\,\Cov(v_0,u_0^2).
\end{equation}
Combining \eqref{eq:Jlinear} and \eqref{eq:uH},
\[
J\le-\eta T\Cov(v_0,u_0^2)+\frac{aTK^2}{2}\,\eta^2e^{\eta K}=-\eta T\Bigl(\Cov(v_0,u_0^2)-\frac{aK^2}{2}\,\eta\,e^{\eta K}\Bigr).
\]
The constants $a$, $T$, $K$ and $\Cov(v_0,u_0^2)$ do not depend on $\eta$. The term in parentheses tends to $\Cov(v_0,u_0^2)>0$ as $\eta\to0$, so it is positive for all sufficiently small $\eta>0$. For such $\eta$, $J<0$.
\end{proof}

\subsection*{Choice of \texorpdfstring{$\eta$}{eta}}

From now on we fix $\eta>0$ so small that Lemma~\ref{lem:J} holds. This fixes $z_\eta$ and $J<0$.

\section{Embedding into a chemostat}\label{sec:embedding}
Let $\eps>0$ be small. For positive constants $\alpha$, $\beta$ and $\kappa$ to be chosen below, set
\begin{equation}\label{eq:parameters}
D=\eps\kappa,\qquad
\Sin=1+\frac1{\eps\kappa},\qquad
d_1=\frac1{\eps\alpha},\qquad
d_2=\frac1{\eps\beta}.
\end{equation}
On the interval $S\in[3/4,5/4]$, we prescribe the growth functions
\begin{equation}\label{eq:localgrowth}
f_1(S)=d_1+(S-1),\qquad
f_2(S)=d_2+g_\mu(S-1).
\end{equation}
In Section~\ref{sec:verification} we extend them to $[0,\infty)$ so that \eqref{eq:monotone} holds. Along the periodic solution we construct, $S$ will remain in the interval $(3/4,5/4)$, so only the formulas \eqref{eq:localgrowth} will matter there.

\begin{remark}[Orders of magnitude]
For small $\eps$, the dilution rate $D$ is small, the input concentration $\Sin$ and the removal rates $d_i$ are large, and the growth rates are large and nearly equal to the removal rates. The change of variables below shows that $S$ stays close to $1$, $x_1$ is of order $\eps$, and $x_2$ is of order $\eps^2$.
\end{remark}

To express \eqref{eq:chemostat} as a perturbation of the oscillator \eqref{eq:oscillator} coupled to the linear equation \eqref{eq:zlinear}, we introduce the variables $(u,v,z)$ by
\begin{equation}\label{eq:change}
S=1+u,\qquad x_1=\frac{e^v}{d_1}=\eps\alpha e^v,\qquad
x_2=\frac{\eps z}{d_2}=\eps^2\beta z.
\end{equation}
This change is invertible on the set where $x_1>0$ and $x_2>0$, with the inverse
\begin{equation}\label{eq:inverse}
 u=S-1, \qquad  v=\log(d_1x_1), \qquad z=\frac{d_2 x_2}{\eps}.
\end{equation}
Consider the \emph{auxiliary system}
\begin{equation}\label{eq:perturbed}
\begin{cases}
\dot u=1-e^v-\eps\bigl[\kappa u+\alpha ue^v+\bigl(1+\eps\beta g_\mu(u)\bigr)z\bigr], &\\
\dot v=u, &\\
\dot z=g_\mu(u)\,z.&
\end{cases}
\end{equation}

\begin{lemma}[Exact equivalence]\label{lem:equivalence}
Let $\eps,\kappa,\alpha,\beta>0$, let $\mu\in\R$, and define $D,\Sin,d_1,d_2$ by \eqref{eq:parameters}. Let $f_1,f_2$ be any functions on $[0,\infty)$ that agree with \eqref{eq:localgrowth} on $[3/4,5/4]$. Let $I$ be an interval of times, and let $(u,v,z)$ and $(S,x_1,x_2)$ be $C^1$ functions on $I$ related by \eqref{eq:change}, with $|u(t)|\le1/4$ for all $t\in I$. Then $(S,x_1,x_2)$ solves the chemostat system \eqref{eq:chemostat} on $I$ if and only if $(u,v,z)$ solves the auxiliary system \eqref{eq:perturbed} on $I$.
\end{lemma}

\begin{proof}
Since $|u|\le1/4$, we have $S\in[3/4,5/4]$, so the growth functions are given by \eqref{eq:localgrowth}. We compute each term of \eqref{eq:chemostat} in the new variables, using \eqref{eq:parameters}.

\emph{Dilution term.}
\[
D(\Sin-S)=\eps\kappa\Bigl(1+\frac{1}{\eps\kappa}-1-u\Bigr)=1-\eps\kappa u.
\]

\emph{Consumption by species 1.} Since $f_1(S)=d_1+u$ and $1/d_1=\eps\alpha$,
\[
f_1(S)x_1=(d_1+u)\frac{e^v}{d_1}=\Bigl(1+\frac{u}{d_1}\Bigr)e^v=(1+\eps\alpha u)e^v.
\]

\emph{Consumption by species 2.} Since $f_2(S)=d_2+g_\mu(u)$ and $1/d_2=\eps\beta$,
\[
f_2(S)x_2=\bigl(d_2+g_\mu(u)\bigr)\frac{\eps z}{d_2}=\eps\bigl(1+\eps\beta g_\mu(u)\bigr)z.
\]

\emph{Substrate equation.} Since $\dot S=\dot u$, the first equation of \eqref{eq:chemostat} is equivalent to
\[
\dot u=1-\eps\kappa u-(1+\eps\alpha u)e^v-\eps\bigl(1+\eps\beta g_\mu(u)\bigr)z,
\]
which, after collecting the terms of order $\eps$, is the first equation of \eqref{eq:perturbed}.

\emph{Species 1.} We have $f_1(S)-d_1=u$ and $\dot x_1=\dot v\,e^v/d_1=\dot v\,x_1$. Hence the second equation of \eqref{eq:chemostat}, $\dot x_1=u\,x_1$, is equivalent to $\dot v\,x_1=u\,x_1$. Since $x_1>0$, this is equivalent to $\dot v=u$.

\emph{Species 2.} We have $f_2(S)-d_2=g_\mu(u)$ and $\dot x_2=(\eps/d_2)\dot z$. Hence the third equation of \eqref{eq:chemostat}, $\dot x_2=g_\mu(u)x_2$, is equivalent to $(\eps/d_2)\dot z=g_\mu(u)(\eps/d_2)z$, that is, to $\dot z=g_\mu(u)z$.

Each step is an equivalence, which proves the lemma.
\end{proof}

From now on, we regard \eqref{eq:perturbed} as a system in its own right. Its right-hand side is a polynomial in $u$, $z$, $\eps$, $\kappa$ and $\mu$, multiplied in places by $e^v$. It is therefore a smooth function of $(u,v,z)\in\R^3$ and of the parameters $(\eps,\kappa,\mu)\in\R^3$. We allow \emph{all} real values of $u,v,z$ and \emph{all} real $\eps$, including $\eps=0$ and $\eps<0$, even though only $\eps>0$ and $|u|\le1/4$ correspond to a chemostat. This is what makes the implicit function theorem applicable at $\eps=0$. At $\eps=0$, the system \eqref{eq:perturbed} reduces to the oscillator \eqref{eq:oscillator} for $(u,v)$, together with the linear equation $\dot z=g_\mu(u)z$. In particular, for $\eps=0$ and $\mu=M$, the triple $(u_0,v_0,z_\eta)$ from Sections~\ref{sec:oscillator} and~\ref{sec:profile} is a $T$-periodic solution of \eqref{eq:perturbed}.

For $\eps>0$, the energy can increase or decrease along a trajectory. The following identity separates the contributions of dilution and the two species.

\begin{lemma}[Energy identity]\label{lem:energyderivative}
Along every solution of \eqref{eq:perturbed}, the energy $\E(u,v)$ from \eqref{eq:energy} satisfies
\begin{equation}\label{eq:energyderivative}
\frac{d}{dt}\E(u,v)=-\eps\bigl[\kappa u^2+\alpha u^2e^v+u\bigl(1+\eps\beta g_\mu(u)\bigr)z\bigr].
\end{equation}
\end{lemma}

\begin{proof}
Write $Q=\kappa u+\alpha ue^v+(1+\eps\beta g_\mu(u))z$, so that $\dot u=1-e^v-\eps Q$. Then
\[
\frac{d}{dt}\E=u\dot u+(e^v-1)\dot v=u(1-e^v)-\eps uQ+(e^v-1)u=-\eps uQ,
\]
which is \eqref{eq:energyderivative}.
\end{proof}

The three terms in \eqref{eq:energyderivative} have a clear meaning. The terms $\kappa u^2$ (from dilution) and $\alpha u^2e^v$ (from the dependence of $f_1$ on $S$) are nonnegative, so they can only decrease the energy. The term $u(1+\eps\beta g_\mu)z$ comes from consumption by species~2, and it can have either sign.

We now choose $\alpha$ and $\beta$ and determine the limiting value $\kappa_0$ of $\kappa$. Define
\begin{equation}\label{eq:AB}
A=\int_0^T u_0^2(t)\,dt=TM>0,\qquad
B=\int_0^T u_0^2(t) e^{v_0(t)}\,dt>0.
\end{equation}
Both integrals are positive because their integrands are continuous, nonnegative, and not identically zero. In fact, they are equal.

\begin{lemma}\label{lem:AB}
$A=B$.
\end{lemma}

\begin{proof}
By the first equation of \eqref{eq:oscillator}, $e^{v_0}-1=-\dot u_0$. Hence
\[
B-A=\int_0^Tu_0^2\bigl(e^{v_0}-1\bigr)\,dt=-\int_0^Tu_0^2\,\dot u_0\,dt=-\Bigl[\frac{u_0^3}{3}\Bigr]_0^T=0,
\]
because $u_0$ is $T$-periodic.
\end{proof}

We keep separate names for $A$ and $B$, because they arise from different terms of \eqref{eq:energyderivative}: $A$ from dilution and $B$ from consumption by species~1. Recall that $J<0$ by Lemma~\ref{lem:J}. We fix
\begin{equation}\label{eq:choices}
\alpha=-\frac{J}{2B}>0,\qquad
\beta=2\alpha>0,\qquad
\kappa_0=-\frac{J}{2A}>0.
\end{equation}
By Lemma~\ref{lem:AB}, $\alpha=\kappa_0=-J/(2A)$. Then
\begin{equation}\label{eq:balance}
\kappa_0A+\alpha B+J=-\frac J2-\frac J2+J=0.
\end{equation}

\begin{remark}[Meaning of the balance]\label{rem:balance}
For small $\eps$, the solution with initial data $(0,v_+,1)$ of \eqref{eq:perturbed} stays close to $(u_0,v_0,z_{0,\mu})$ over one period. By \eqref{eq:energyderivative}, its energy therefore changes over one period by approximately $-\eps(\kappa A+\alpha B+J)$ when $\mu=M$. The identity \eqref{eq:balance} says that, for $\kappa=\kappa_0$, the energy removed by dilution and by species~1 is exactly compensated, to leading order, by the energy supplied by species~2. The constant $\beta$ does not enter at leading order. We choose $\beta=2\alpha$ only to make the removal rates $d_1=1/(\eps\alpha)$ and $d_2=1/(\eps\beta)$ different. Any other positive $\beta\ne\alpha$ would do as well.
\end{remark}

\section{Persistence of the periodic solution}\label{sec:persistence}

The constants $a$, $\eta$, $\alpha$ and $\beta$ are now fixed. We look for parameters $p=(\eps,\kappa,\mu)$ near
\[
p_0=(0,\kappa_0,M)
\]
for which \eqref{eq:perturbed} has a periodic solution. We use the same starting point as the limiting periodic solution:
\begin{equation}\label{eq:initial}
(u(0),v(0),z(0))=(0,v_+,1),
\end{equation}
with $v_+$ as in \eqref{eq:phase}. Let $y(t;p)=(u(t;p),v(t;p),z(t;p))$ be the solution of \eqref{eq:perturbed} with initial value \eqref{eq:initial}. At $p=p_0$, this solution is exactly $(u_0,v_0,z_\eta)$, so
\[
u(T;p_0)=0,\qquad v(T;p_0)=v_+,\qquad z(T;p_0)=1.
\]

For $p$ near $p_0$, we first determine a time $\tau(p)$ near $T$ at which the trajectory crosses the plane $u=0$ in the downward direction. The remaining two coordinates must return to $v_+$ and $1$. We express these requirements as two equations that remain smooth at $\eps=0$ and solve them for $\kappa$ and $\mu$.

\begin{lemma}[Return time]\label{lem:tau}
There exist $\delta\in(0,T/2)$, an open neighborhood $P$ of $p_0$ in $\R^3$ and a smooth function $\tau:P\to(T-\delta,T+\delta)$ with the following properties.
\begin{enumerate}[label=(\alph*),leftmargin=2em]
\item For every $p\in P$, the solution $y(t;p)$ exists on $[0,T+\delta]$, and the map $(t,p)\mapsto y(t;p)$ is smooth on an open set containing $[0,T+\delta]\times P$.
\item $\tau(p_0)=T$, and for every $p\in P$, $\tau(p)$ is the unique $t\in(T-\delta,T+\delta)$ with $u(t;p)=0$.
\item $v(\tau(p);p)>0$ for every $p\in P$.
\item $\tau(0,\kappa,\mu)=T$ whenever $(0,\kappa,\mu)\in P$.
\end{enumerate}
\end{lemma}

\begin{proof}
(a) At $p_0$ the solution is periodic and hence exists on $[0,2T]$. By Lemma~\ref{fact:ode}(b), the solution exists and depends smoothly on $(t,p)$ on a neighborhood of $[0,2T]\times P$ for some open neighborhood $P$ of $p_0$. This gives (a) for every $0<\delta<T/2$. We shrink $P$ as needed below.

(b) Consider the smooth function $\Phi(t,p)=u(t;p)$. We have $\Phi(T,p_0)=u_0(T)=0$. Since $u$ satisfies the first equation of \eqref{eq:perturbed}, which reduces to $\dot u=1-e^v$ at $\eps=0$,
\[
\partial_t\Phi(T,p_0)=\dot u_0(T)=1-e^{v_0(T)}=1-e^{v_+}<0,
\]
because $v_+>0$. Thus the crossing at $T$ is transverse and downward. The implicit function theorem (Lemma~\ref{fact:ift}) gives a smooth function $\tau$ with $\tau(p_0)=T$ whose graph describes all zeros of $\Phi$ in a neighborhood of $(T,p_0)$. Choose $0<\delta<T/2$ and shrink $P$ so that $(T-\delta,T+\delta)\times P$ lies in this neighborhood. By continuity, we may further shrink $P$ so that $|\tau(p)-T|<\delta$ and $\partial_t\Phi(\tau(p),p)<0$ throughout $P$. This proves (b).

(c) The map $p\mapsto v(\tau(p);p)$ is continuous and takes the value $v(T;p_0)=v_+>0$ at $p_0$. Shrinking $P$, we may assume it stays in $(v_+/2,3v_+/2)$.

(d) At $\eps=0$, the equations for $(u,v)$ in \eqref{eq:perturbed} reduce to \eqref{eq:oscillator}. These equations, and the initial data $(0,v_+)$, do not involve $\kappa$ or $\mu$. By uniqueness of solutions, $(u(t;0,\kappa,\mu),v(t;0,\kappa,\mu))=(u_0(t),v_0(t))$, so $u(T;0,\kappa,\mu)=u_0(T)=0$. Thus $t=T$ is a zero of $u(\cdot;0,\kappa,\mu)$ in $(T-\delta,T+\delta)$, and by the uniqueness in (b), $\tau(0,\kappa,\mu)=T$.
\end{proof}

For $p=(\eps,\kappa,\mu)\in P$, write $(u,v,z)=y(\cdot;p)$ and $\tau=\tau(p)$, and define
\begin{align}
F_1(\eps,\kappa,\mu)
&=\int_0^{\tau}\Bigl[\kappa u^2+\alpha u^2e^v+u\bigl(1+\eps\beta g_\mu(u)\bigr)z\Bigr]dt,\label{eq:F1}\\
F_2(\eps,\kappa,\mu)
&=\int_0^{\tau} g_\mu\bigl(u(t)\bigr)\,dt.\label{eq:F2}
\end{align}
The next lemma relates $F_1$ and $F_2$ to the return conditions for $v$ and $z$.

\begin{lemma}[Return conditions]\label{lem:return}
Let $p=(\eps,\kappa,\mu)\in P$.
\begin{enumerate}[label=(\alph*),leftmargin=2em]
\item $F_1$ and $F_2$ are smooth functions on $P$.
\item If $\eps\ne0$, then $v(\tau(p);p)=v_+$ if and only if $F_1(p)=0$.
\item $z(\tau(p);p)=1$ if and only if $F_2(p)=0$.
\item If $\eps\ne0$ and $F_1(p)=F_2(p)=0$, then $y(\tau(p);p)=(0,v_+,1)=y(0;p)$, and $y(\cdot;p)$ is a periodic solution of \eqref{eq:perturbed} with period $\tau(p)$.
\end{enumerate}
\end{lemma}

\begin{proof}
Write $\tau=\tau(p)$.

(a) Each of $F_1$ and $F_2$ has the form $\int_0^{\tau(p)}G(t,p)\,dt$, where $G$ is smooth in $(t,p)$ by Lemma~\ref{lem:tau}(a) and the integrand is a smooth function of $(u,v,z,p)$. The function $\Gamma(s,p)=\int_0^sG(t,p)\,dt$ is smooth: its derivative in $s$ is $G(s,p)$, and its derivatives in $p$ may be taken under the integral sign. Since $\tau$ is smooth, so is $p\mapsto\Gamma(\tau(p),p)$.

(b) Integrating \eqref{eq:energyderivative} from $0$ to $\tau$ gives
\[
\E\bigl(u(\tau),v(\tau)\bigr)-\E\bigl(u(0),v(0)\bigr)=-\eps F_1(p).
\]
Since $u(0)=u(\tau)=0$, the kinetic term $u^2/2$ vanishes at both ends, and therefore
\begin{equation}\label{eq:Vbalance}
V\bigl(v(\tau)\bigr)-V(v_+)=-\eps F_1(p).
\end{equation}
Both $v(\tau)$ and $v_+$ are positive (Lemma~\ref{lem:tau}(c)), and $V$ is strictly increasing on $[0,\infty)$ (Lemma~\ref{lem:energy}(b)). Hence $v(\tau)=v_+$ if and only if $V(v(\tau))=V(v_+)$. Since $\eps\ne0$, this holds if and only if $F_1(p)=0$.

(c) The equation for $z$ in \eqref{eq:perturbed} is linear in $z$. With $z(0)=1$, its solution is
\[
z(t)=\exp\Bigl(\int_0^tg_\mu\bigl(u(s)\bigr)\,ds\Bigr)>0.
\]
Thus $z(\tau)=e^{F_2(p)}$, which equals $1$ if and only if $F_2(p)=0$.

(d) By Lemma~\ref{lem:tau}(b), $u(\tau)=0$. Parts (b) and (c) give $v(\tau)=v_+$ and $z(\tau)=1$. The system \eqref{eq:perturbed} is autonomous with a smooth right-hand side, so Lemma~\ref{lem:periodic} shows that $y(\cdot;p)$ is $\tau$-periodic.
\end{proof}

\begin{remark}[The scaled energy condition]
When $\eps=0$, energy conservation gives $v(\tau)=v_+$ for every admissible $(\kappa,\mu)$. The derivative of this return condition with respect to $\kappa$ therefore vanishes at $\eps=0$. By \eqref{eq:Vbalance}, dividing the change in potential energy by $-\eps$ for $\eps\ne0$ yields $F_1$, which extends smoothly to $\eps=0$ by \eqref{eq:F1}. We show next that its derivative with respect to $\kappa$ at $p_0$ is positive.
\end{remark}

\begin{lemma}\label{lem:Fat0}
For $(0,\kappa,\mu)\in P$,
\begin{align}
F_1(0,\kappa,\mu)&=\kappa A+\alpha B+\int_0^Tu_0(t)\,z_{0,\mu}(t)\,dt,\label{eq:F1at0}\\
F_2(0,\kappa,\mu)&=\eta T(M-\mu),\label{eq:F2at0}
\end{align}
where $z_{0,\mu}$ is given by \eqref{eq:z0mu}. Consequently,
\[
F_1(0,\kappa_0,M)=0,\qquad F_2(0,\kappa_0,M)=0,
\]
and
\begin{equation}\label{eq:jacobian}
\frac{\partial(F_1,F_2)}{\partial(\kappa,\mu)}\bigg|_{p=p_0}
=\begin{pmatrix}
A & \partial_\mu F_1(p_0)\\
0 & -\eta T
\end{pmatrix},
\qquad
\det\frac{\partial(F_1,F_2)}{\partial(\kappa,\mu)}\bigg|_{p=p_0}=-A\eta T\ne0.
\end{equation}
\end{lemma}

\begin{proof}
By Lemma~\ref{lem:tau}(d), $\tau(0,\kappa,\mu)=T$, and, as shown in its proof, $(u,v)=(u_0,v_0)$ when $\eps=0$. The $z$-component then solves \eqref{eq:zlinear}, so it equals $z_{0,\mu}$. It depends on $\mu$ but not on $\kappa$. Substituting into \eqref{eq:F1} with $\eps=0$, so that the factor $1+\eps\beta g_\mu$ equals $1$, and using \eqref{eq:AB}, gives \eqref{eq:F1at0}.

For \eqref{eq:F2at0}, substitute \eqref{eq:g} into \eqref{eq:F2} with $\tau=T$ and $u=u_0$. Using $\int_0^Tu_0\,dt=0$ (Lemma~\ref{lem:zeroavg}) and $\int_0^Tu_0^2\,dt=TM$,
\[
F_2(0,\kappa,\mu)=\eta\int_0^T\bigl(u_0+u_0^2-\mu\bigr)\,dt=\eta(0+TM-T\mu)=\eta T(M-\mu).
\]

At $\mu=M$ we have $z_{0,M}=z_\eta$, so the last integral in \eqref{eq:F1at0} equals $J$. By \eqref{eq:balance}, $F_1(0,\kappa_0,M)=\kappa_0A+\alpha B+J=0$. Clearly $F_2(0,\kappa_0,M)=0$.

Differentiating \eqref{eq:F1at0} and \eqref{eq:F2at0} with respect to $\kappa$ and $\mu$ at fixed $\eps=0$ gives \eqref{eq:jacobian}. The determinant is nonzero since $A,\eta,T>0$.
\end{proof}

The upper-right entry of the Jacobian matrix in \eqref{eq:jacobian} plays no role in the invertibility of the matrix. For completeness, $z_{0,\mu}(t)=z_\eta(t)e^{-\eta(\mu-M)t}$ by \eqref{eq:z0mu}, so $\partial_\mu F_1(p_0)=-\eta\int_0^Tt\,u_0(t)z_\eta(t)\,dt$.

We can now solve the return conditions.

\begin{proposition}\label{prop:IFT}
There are $\eps_1>0$ and smooth functions $\kappa,\mu:(-\eps_1,\eps_1)\to\R$ such that, for all $|\eps|<\eps_1$,
\begin{gather*}
\kappa(0)=\kappa_0,\qquad\mu(0)=M,\qquad (\eps,\kappa(\eps),\mu(\eps))\in P,\\
F_1\bigl(\eps,\kappa(\eps),\mu(\eps)\bigr)=0,\qquad F_2\bigl(\eps,\kappa(\eps),\mu(\eps)\bigr)=0.
\end{gather*}
\end{proposition}

\begin{proof}
We apply the implicit function theorem (Lemma~\ref{fact:ift}) to $\Psi=(F_1,F_2):P\to\R^2$, with $x=\eps\in\R$ as the parameter and $y=(\kappa,\mu)\in\R^2$ as the unknown, at the point $(x_0,y_0)=(0,(\kappa_0,M))$. By Lemma~\ref{lem:return}(a), $\Psi$ is smooth. By Lemma~\ref{lem:Fat0}, $\Psi(p_0)=0$ and $D_y\Psi(p_0)$ is invertible. The implicit function theorem gives the functions $\kappa(\eps)$ and $\mu(\eps)$ on an interval $(-\eps_1,\eps_1)$. Shrinking $\eps_1$ if necessary, $(\eps,\kappa(\eps),\mu(\eps))$ stays in the open set $P$, because it depends continuously on $\eps$ and equals $p_0\in P$ at $\eps=0$.
\end{proof}

For $0<\eps<\eps_1$, write
\[
p(\eps)=(\eps,\kappa(\eps),\mu(\eps)),\qquad
(u_\eps,v_\eps,z_\eps)=y(\cdot\,;p(\eps)),\qquad
\tau_\eps=\tau(p(\eps)).
\]
By Lemma~\ref{lem:return}(d), $(u_\eps,v_\eps,z_\eps)$ is a $\tau_\eps$-periodic solution of \eqref{eq:perturbed}.

We record the properties needed to recover a positive chemostat solution.

\begin{lemma}\label{lem:props}
There is $\eps_2\in(0,\eps_1)$ such that, for every $0<\eps<\eps_2$:
\begin{enumerate}[label=(\alph*),leftmargin=2em]
\item $\kappa(\eps)>0$ and $0<\mu(\eps)<\dfrac{5}{16}$;
\item $(u_\eps,v_\eps,z_\eps)$ is not constant;
\item $|u_\eps(t)|<\dfrac14$ for all $t\in\R$;
\item $z_\eps(t)>0$ for all $t\in\R$.
\end{enumerate}
\end{lemma}

\begin{proof}
(a) As $\eps\to0$, $\kappa(\eps)\to\kappa_0>0$ and $\mu(\eps)\to M$, where $0<M<1/64<5/16$ by \eqref{eq:u0bound}. By continuity, these strict inequalities persist for small $\eps$.

(b) At $t=0$ we have $u=0$, $v=v_+$ and $z=1$. Hence, by \eqref{eq:perturbed} and \eqref{eq:g},
\[
\dot u_\eps(0)=1-e^{v_+}-\eps\bigl(1+\eps\beta g_{\mu(\eps)}(0)\bigr)=1-e^{v_+}-\eps\bigl(1-\eps\beta\eta\mu(\eps)\bigr).
\]
As $\eps\to0$, this tends to $1-e^{v_+}<0$, so it is nonzero for small $\eps$. A constant solution would have $\dot u_\eps(0)=0$.

(c) By Lemma~\ref{lem:tau}(a), the map $(t,p)\mapsto u(t;p)$ is continuous on $[0,T+\delta]\times\overline{P'}$ for some compact neighborhood $\overline{P'}\subset P$ of $p_0$. On this compact set it is uniformly continuous. Since $p(\eps)\to p_0$, we have
\[
\sup_{0\le t\le T+\delta}\bigl|u_\eps(t)-u_0(t)\bigr|\longrightarrow0\qquad(\eps\to0).
\]
Choose $\eps_2$ so that this supremum is less than $1/8$ for $0<\eps<\eps_2$. By \eqref{eq:u0bound}, $|u_0(t)|\le a<1/8$, so $|u_\eps(t)|<1/4$ for $t\in[0,T+\delta]$. Since $\tau_\eps<T+\delta$ by Lemma~\ref{lem:tau}, this covers a full period $[0,\tau_\eps]$. By periodicity, $|u_\eps(t)|<1/4$ for all $t\in\R$.

(d) As in the proof of Lemma~\ref{lem:return}(c), $z_\eps(t)=\exp\bigl(\int_0^tg_{\mu(\eps)}(u_\eps(s))\,ds\bigr)>0$ for all $t$.
\end{proof}

\section{Return to the chemostat and proof of the main result}\label{sec:verification}

Let $0<\eps<\eps_2$ be sufficiently small and set $\kappa=\kappa(\eps)$ and $\mu=\mu(\eps)$ as in Proposition~\ref{prop:IFT}. Define $D,\Sin,d_1,d_2$ by \eqref{eq:parameters}, with $\alpha,\beta$ given by \eqref{eq:choices} for the fixed $a$ and $\eta$. These parameters are positive by Lemma~\ref{lem:props}(a) and \eqref{eq:choices}, and
\[
d_1=\frac1{\eps\alpha},\qquad d_2=\frac1{\eps\beta}=\frac1{2\eps\alpha}=\frac{d_1}{2}.
\]

We verify the monotonicity of the growth functions $f_1$ and $f_2$ as in \eqref{eq:monotone}. For $S\in[3/4,5/4]$, differentiating \eqref{eq:localgrowth} and using \eqref{eq:gincreasing} gives
\[
f_1'(S)=1,\qquad f_2'(S)=g_\mu'(S-1)=\eta(2S-1)\ge\frac\eta2>0.
\]
On this interval, $f_1(S)\ge d_1-1/4$ and $f_2(S)\ge d_2-\eta(3/16+\mu)$, because $u+u^2\ge-3/16$ for $u\ge -1/4$. Since $d_1,d_2\to\infty$ as $\eps\to0$ while the corrections stay bounded, both local growth functions are positive on $[3/4,5/4]$ for small $\eps$.

On $[3/4,5/4]$, the equation $f_1(S)=d_1$ gives $\lambda_1=1$, while $f_2(S)=d_2$ is equivalent to $u+u^2=\mu$ with $u=S-1$. The function $u\mapsto u+u^2$ is strictly increasing on $[-1/4,1/4]$ and maps $[0,1/4]$ onto $[0,5/16]$. Since $0<\mu<5/16$ by Lemma~\ref{lem:props}(a), the unique root in this interval lies in $(0,1/4)$. Hence
\begin{equation}\label{eq:lambda2}
\lambda_2=1+\frac{\sqrt{1+4\mu}-1}{2}\in\Bigl(1,\frac54\Bigr).
\end{equation}
The input concentration $\Sin=1+1/(\eps\kappa(\eps))\to\infty$ as $\eps\to0$, so $\Sin>5/4$ for small $\eps$. Altogether,
\[
0<\lambda_1=1<\lambda_2<\frac54<\Sin.
\]
These break-even concentrations remain the unique ones after the extension below, because the extended growth functions are strictly increasing on $[0,\infty)$.

It remains to extend the functions \eqref{eq:localgrowth} from $[3/4,5/4]$ to $[0,\infty)$ so that \eqref{eq:monotone} holds. Let
\[
L=\frac34,\qquad R=\frac54,\qquad b_i=f_i(L),\qquad m_i=f_i'(L)>0\qquad(i=1,2),
\]
computed from the local formulas. Explicitly, $m_1=1$, $b_1=d_1-\tfrac14$, $m_2=\eta/2$ and $b_2=d_2-\eta\bigl(\tfrac{3}{16}+\mu\bigr)$. Since $b_i\to\infty$ as $\eps\to0$ while $m_i$ is fixed, we may assume that
\begin{equation}\label{eq:bcondition}
b_i>\frac{Lm_i}{2}\qquad(i=1,2).
\end{equation}
Define
\begin{equation}\label{eq:extension}
\widetilde f_i(S)=
\begin{cases}
\displaystyle m_iS+\frac{2(b_i-Lm_i)}{L^2}\Bigl(LS-\frac{S^2}{2}\Bigr),&0\le S<L,\\[8pt]
f_i(S),&L\le S\le R,\\[4pt]
f_i(R)+f_i'(R)(S-R),&S>R.
\end{cases}
\end{equation}

\begin{lemma}\label{lem:extension}
For $i=1,2$, the function $\widetilde f_i$ is $C^1$ on $[0,\infty)$, satisfies $\widetilde f_i(0)=0$ and $\widetilde f_i'(S)>0$ for all $S>0$, maps $[0,\infty)$ into $[0,\infty)$, and agrees with $f_i$ on $[L,R]$.
\end{lemma}

\begin{proof}
Write $c_i=2(b_i-Lm_i)/L^2$. On $[0,L]$, the first formula gives $\widetilde f_i(0)=0$ and
\[
\widetilde f_i(L)=m_iL+c_i\frac{L^2}{2}=m_iL+(b_i-Lm_i)=b_i=f_i(L).
\]
Its derivative is the affine function
\[
\widetilde f_i'(S)=m_i+c_i(L-S),
\]
with values $\widetilde f_i'(L)=m_i=f_i'(L)>0$ and $\widetilde f_i'(0)=m_i+c_iL=2b_i/L-m_i$, which is positive by \eqref{eq:bcondition}. An affine function that is positive at both endpoints of an interval is positive on the whole interval, so $\widetilde f_i'>0$ on $[0,L]$. On $[R,\infty)$, the third formula has value $f_i(R)$ and slope $f_i'(R)$ at $S=R$. Both slopes are positive since $f_1'(R)=1$ and $f_2'(R)=\eta(2R-1)=3\eta/2$.

At $S=L$ and at $S=R$, the values and the first derivatives of adjacent pieces agree, and each piece is $C^1$. Hence $\widetilde f_i\in C^1([0,\infty))$, and $\widetilde f_i'>0$ on $(0,\infty)$. Being strictly increasing with $\widetilde f_i(0)=0$, $\widetilde f_i$ is nonnegative.
\end{proof}

\begin{remark}
The extension is $C^1$, as required by \eqref{eq:monotone}. In general, the second derivatives of adjacent pieces need not agree. For instance, $\widetilde f_2''$ has one-sided limits $2\eta$ and $0$ at $R$. The first growth function, however, is affine across $R$.
\end{remark}

\begin{proof}[Proof of Theorem~\ref{thm:main}]
Fix $\eps\in(0,\eps_2)$ small enough for all the requirements of this section. Let $D,\Sin,d_1,d_2$ be given by \eqref{eq:parameters} with $\kappa=\kappa(\eps)$, and let the growth functions be $\widetilde f_1,\widetilde f_2$ from \eqref{eq:extension} with $\mu=\mu(\eps)$. We verify the claims of Theorem~\ref{thm:main}.

\emph{Hypotheses.} The constants $D,\Sin,d_1,d_2$ are positive and $d_1=2d_2$. The growth functions are $C^1$ and satisfy \eqref{eq:monotone} (Lemma~\ref{lem:extension}). The break-even concentrations satisfy $0<\lambda_1<\lambda_2<\Sin$.

\emph{The periodic solution.} Let $(u_\eps,v_\eps,z_\eps)$ be the $\tau_\eps$-periodic solution of \eqref{eq:perturbed} from Section~\ref{sec:persistence}, and define
\[
S(t)=1+u_\eps(t),\qquad x_1(t)=\frac{e^{v_\eps(t)}}{d_1},\qquad x_2(t)=\frac{\eps z_\eps(t)}{d_2}.
\]
By Lemma~\ref{lem:props}(c), $|u_\eps(t)|<1/4$ for all $t$. The functions $\widetilde f_i$ agree with \eqref{eq:localgrowth} on $[3/4,5/4]$. Lemma~\ref{lem:equivalence}, applied on $I=\R$, therefore shows that $(S,x_1,x_2)$ solves \eqref{eq:chemostat}.

\emph{Positivity.} We have $3/4<S(t)<5/4$, $x_1(t)>0$ because $e^{v_\eps(t)}>0$, and $x_2(t)>0$ because $z_\eps(t)>0$ (Lemma~\ref{lem:props}(d)) and $\eps/d_2>0$.

\emph{Periodicity and nonconstancy.} $(S,x_1,x_2)$ is $\tau_\eps$-periodic because $(u_\eps,v_\eps,z_\eps)$ is. It is not constant because the change of variables \eqref{eq:change} is injective and $(u_\eps,v_\eps,z_\eps)$ is not constant (Lemma~\ref{lem:props}(b)).

\emph{Failure of \eqref{eq:conjecture}.} The initial data satisfy $S(0)=1\ge0$, $x_1(0)>0$ and $x_2(0)>0$. Since $x_2$ is continuous, periodic and positive,
\[
\liminf_{t\to\infty}x_2(t)=\min_{0\le t\le\tau_\eps}x_2(t)>0,
\]
so $x_2(t)\not\to0$. Thus the species with the larger break-even concentration persists along this solution, contradicting \eqref{eq:conjecture}.
\end{proof}

\section{Numerical illustration}\label{sec:numerics}

We compare the small-amplitude estimates with numerical averages, compute periodic solutions at specific parameter values and examine their stability. These floating-point calculations are independent of the proof of Theorem~\ref{thm:main}.

We integrate \eqref{eq:oscillator} and \eqref{eq:perturbed} by the classical fourth-order Runge--Kutta method with step size $h=10^{-3}$. We evaluate the time integrals by appending their integrands as additional components of the vector field. The initial conditions are $(0,v_+)$ for the oscillator and $(0,v_+,1)$ for the auxiliary system. The first crossing of $u=0$ after $t=0$ is upward, near half a period, when $v$ attains its minimum. To locate the next downward crossing, we detect a change in $u$ from positive to nonpositive after $t=4$ and bisect the final step, recomputing the Runge--Kutta update from its left endpoint.

For each $\eps>0$ in Table~\ref{tab:orbits}, we start Newton's method at $(\kappa_0,M)$ and solve
\[
 G_1(p)=\frac{v(\tau(p);p)-v_+}{\eps}=0,\qquad
 G_2(p)=\log z(\tau(p);p)=0.
\]
By Lemma~\ref{lem:return}(b)--(c), these equations are equivalent to $F_1(p)=F_2(p)=0$ for $\eps\ne0$. We approximate the Jacobian by centered differences with increment $10^{-5}$. At both $h=10^{-3}$ and $h=5\times10^{-4}$, at most three Newton updates reduced $\max\{|G_1|,|G_2|\}$ below $2\times10^{-12}$. Halving the step size left all displayed digits in Tables~\ref{tab:cov} and~\ref{tab:orbits} unchanged. Table~\ref{tab:cov} compares the computed averages with the asymptotic formulas in Lemma~\ref{lem:covariance}. The ratio $\Cov(v_0,u_0^2)/(a^4/16)$ rounds to $1.0000$ in all three cases, and the period approaches $2\pi$ as $a$ decreases.

\begin{table}[htbp]
\centering
\small
\setlength{\tabcolsep}{4pt}
\begin{tabular}{@{}cccccc@{}}
\toprule
$a$ & $T$ & $\avg{v_0}$ & $-a^2/4$ & $\avg{u_0^2}$ & $\Cov(v_0,u_0^2)\,/\,(a^4/16)$\\
\midrule
$0.2$  & $6.293662$ & $-1.001\times10^{-2}$ & $-1.000\times10^{-2}$ & $1.998\times10^{-2}$ & $1.0000$\\
$0.1$  & $6.285804$ & $-2.501\times10^{-3}$ & $-2.500\times10^{-3}$ & $4.999\times10^{-3}$ & $1.0000$\\
$0.05$ & $6.283840$ & $-6.250\times10^{-4}$ & $-6.250\times10^{-4}$ & $1.250\times10^{-3}$ & $1.0000$\\
\bottomrule
\end{tabular}
\caption{Averages along the periodic orbit of the oscillator \eqref{eq:oscillator} with energy $a^2/2$, compared with Lemma~\ref{lem:covariance}.}
\label{tab:cov}
\end{table}

Now we simulate concrete periodic solutions of\eqref{eq:oscillator} and \eqref{eq:perturbed}. We take $a=\eta=0.1$. The unperturbed orbit gives
\[
v_+\approx0.0983607,\quad T\approx6.285804,\quad M\approx4.99896\times10^{-3},\quad A=B\approx3.142247\times10^{-2}.
\]
The independently computed values of $A$ and $B$ agree to a relative accuracy of $10^{-14}$, consistent with Lemma~\ref{lem:AB}. Substituting the computed value of $J$ into \eqref{eq:choices} gives
\[
J\approx-3.500505\times10^{-6},\quad \alpha=\kappa_0\approx5.570066\times10^{-5},\quad \beta\approx1.114013\times10^{-4}.
\]
For comparison, $-J/(\eta T)\approx5.569\times10^{-6}$ and $\Cov(v_0,u_0^2)\approx6.250\times10^{-6}$. The former is about $11\%$ smaller. For fixed $a$, \eqref{eq:Jlinear} and \eqref{eq:uH} imply that the difference tends to zero as $\eta\to0$. Table~\ref{tab:orbits} lists the parameter values for which the solution of \eqref{eq:perturbed} through $(0,v_+,1)$ returns to its initial point. As $\eps$ decreases, $\kappa(\eps)/\kappa_0$ and $\mu(\eps)/M$ approach one, in agreement with Proposition~\ref{prop:IFT}. In each case $S$ remains in $(3/4,5/4)$, so the local growth laws \eqref{eq:localgrowth} apply throughout the orbit.

\begin{table}[htbp]
\centering
\small
\setlength{\tabcolsep}{3pt}
\resizebox{\linewidth}{!}{%
\begin{tabular}{@{}cccccccc@{}}
\toprule
$\eps$ & $\kappa(\eps)$ & $\kappa(\eps)/\kappa_0$ & $\mu(\eps)$ & $\mu(\eps)/M$ & $\tau_\eps$ & $\lambda_2$ & range of $S$\\
\midrule
$0.05$ & $2.034313\times10^{-4}$ & $3.652$ & $1.112867\times10^{-2}$ & $2.226$ & $6.433422$ & $1.011008$ & $[0.8508,\,1.1492]$\\
$0.02$ & $1.068239\times10^{-4}$ & $1.918$ & $7.152431\times10^{-3}$ & $1.431$ & $6.343651$ & $1.007102$ & $[0.8804,\,1.1196]$\\
$0.01$ & $7.998080\times10^{-5}$ & $1.436$ & $6.026403\times10^{-3}$ & $1.206$ & $6.314533$ & $1.005991$ & $[0.8902,\,1.1098]$\\
\bottomrule
\end{tabular}}
\caption{Numerically computed periodic solutions for $a=0.1$ and $\eta=0.1$.}
\label{tab:orbits}
\end{table}

\begin{figure}[htbp]
 \centering
 \includegraphics[width=\linewidth]{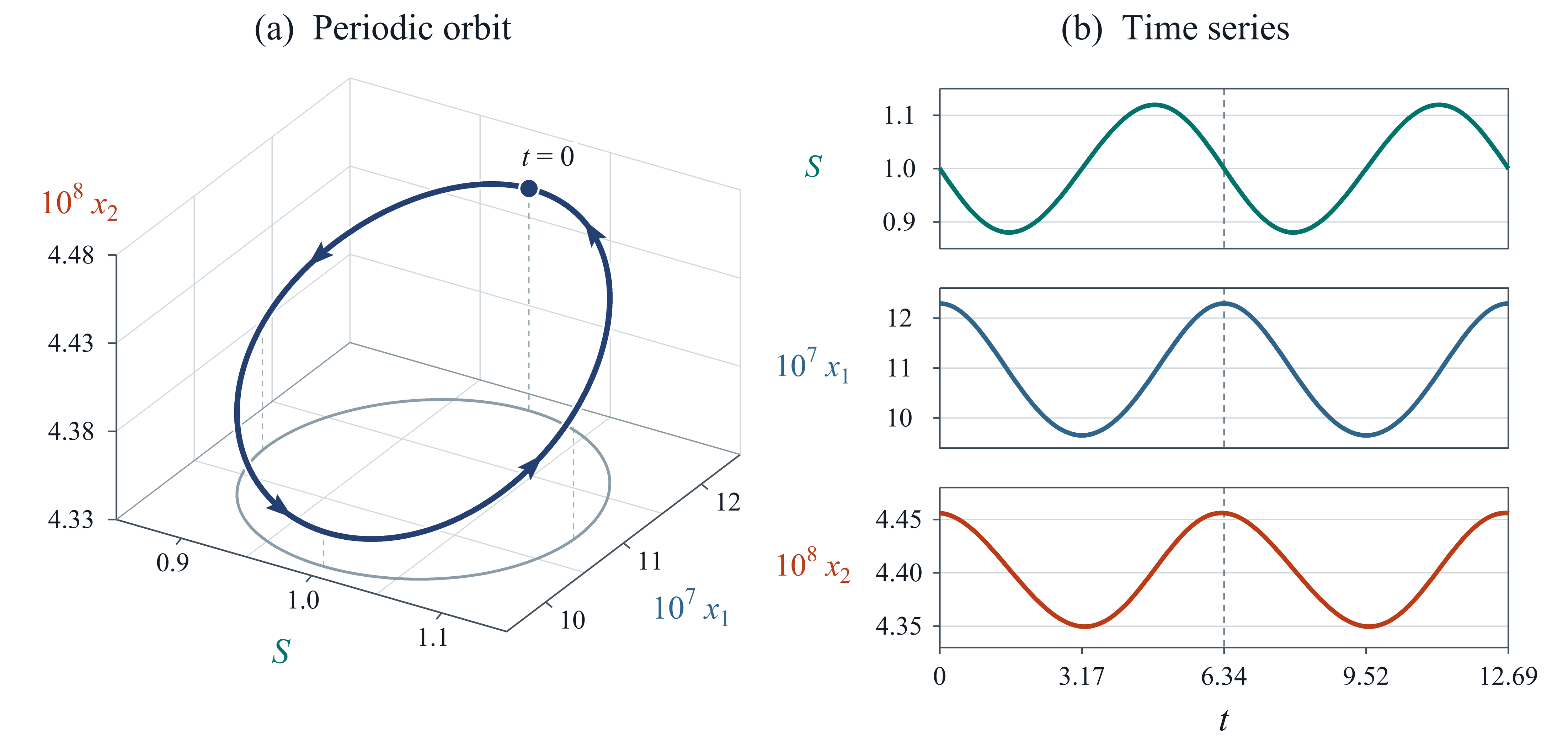}
 \caption{Positive periodic solution of \eqref{eq:chemostat} for $a=\eta=0.1$ and $\eps=0.02$. (a) The dot marks the initial state, the arrows indicate the direction of motion, and the gray curve is the projection onto the $(S,10^7x_1)$ plane. (b) The dashed line marks one period, $t=\tau_\eps\approx6.343651$. The biomass scales are the same in both panels.}
 \label{fig:orbit002}
\end{figure}

For $\eps=0.02$, equations \eqref{eq:parameters} and \eqref{eq:change} give
\begin{align*}
 D\approx2.13648\times10^{-6}, \;\; \Sin \approx4.68061\times10^5,\;\;
 d_1\approx8.97655\times10^5, \;\; d_2\approx4.48828\times10^5.
\end{align*}
The break-even concentrations are $\lambda_1=1$ and $\lambda_2\approx1.007102$. The computed orbit has period $\tau_\eps\approx6.343651$ and initial state
\[
  (S(0),x_1(0),x_2(0))\approx
  (1,\,1.2291585\times10^{-6},\,4.4560530\times10^{-8}).
\]
Figure~\ref{fig:orbit002} shows the orbit and the time series over two consecutive periods. The approximate ranges over one period are
\[
\begin{aligned}
 S \colon [0.880384,\,1.119626],\quad
 10^7x_1 \colon [9.65445,\,12.29158],\qquad
 10^8x_2 \colon [4.34963,\,4.45615].
\end{aligned}
\]
Both populations remain positive. Their peaks occur close together, but at distinct substrate concentrations. As $S$ decreases, species~2 reaches its maximum at $S=\lambda_2$ shortly before species~1 reaches its maximum at $S=\lambda_1$. This order follows directly from the signs of $f_i(S)-d_i$ in \eqref{eq:chemostat}.

Let $\Pi$ be the Poincar\'e map on the section $u=0$ near $(v_+,1)$, in coordinates $(v,z)$. It takes $(v,z)$ to the corresponding pair at the next downward crossing. The nontrivial Floquet multipliers of the periodic orbit are the eigenvalues of $D\Pi(v_+,1)$. The multiplier in the flow direction equals one. We approximate $D\Pi$ by centered differences with increments $10^{-5}$ and $10^{-6}$ at both integration step sizes. For $\eps=0.02$, all four combinations give the same multipliers to six decimal places. Table~\ref{tab:floquet} gives the results for $h=10^{-3}$ and increment $10^{-5}$. In each case, one computed multiplier lies above one and the other lies below one. The calculations therefore suggest that these periodic orbits are of saddle type and orbitally unstable. Both multipliers are close to one, so departures from the orbit can be slow. Theorem~\ref{thm:main} requires only the existence of a positive periodic solution.

\begin{table}[htbp]
\centering
\begin{tabular}{@{}ccc@{}}
\toprule
$\eps$ & eigenvalues of $D\Pi(v_+,1)$ & $\det D\Pi(v_+,1)$ \\
\midrule
$0.05$ & $1.000746,\ \ 0.999172$ & $0.999917$\\
$0.02$ & $1.000298,\ \ 0.999682$ & $0.999979$\\
$0.01$ & $1.000177,\ \ 0.999815$ & $0.999991$\\
\bottomrule
\end{tabular}
\caption{Nontrivial Floquet multipliers of the computed periodic solutions.}
\label{tab:floquet}
\end{table}

\section{Discussion}\label{sec:discussion}

\begin{remark}[The mechanism]
The periodic solution gives an exact interpretation of the effect of substrate fluctuations. Taking time averages of $\dot v_\eps=u_\eps$ and $\dot z_\eps/z_\eps=g_{\mu(\eps)}(u_\eps)$ over one period yields
\[
 \avg{S}=\lambda_1=1,\qquad
 \mu(\eps)=\avg{(S-1)^2}
          =(\lambda_2-1)+(\lambda_2-1)^2.
\]
Thus the variance of the substrate concentration determines the gap between the break-even concentrations. The convexity of the second growth function on the range of $S$ allows species~2 to persist even though $\avg{S}<\lambda_2$. In turn, the positive covariance in \eqref{eq:covariance2} makes the contribution of species~2 to the energy balance positive at leading order, offsetting the losses due to dilution and consumption by species~1.
\end{remark}

\begin{remark}[Biological interpretation of the parameters]\label{rem:interpretation}
For small $\eps$, both removal rates exceed the dilution rate. Indeed, $d_i-D=1/(\eps\alpha_i)-\eps\kappa>0$, where $\alpha_1=\alpha$ and $\alpha_2=\beta$. Thus the construction is compatible with the interpretation $d_i=D+\delta_i$, where $\delta_i>0$ is a species-specific death rate. The parameter regime is extreme, with slow dilution, a high input concentration and high death rates nearly balanced by growth.
\end{remark}

\begin{remark}[When all removal rates equal the dilution rate]
Adding the equations of \eqref{eq:general} gives
\[
\frac{d}{dt}\Bigl(S+\sum_ix_i\Bigr)=D\Bigl(\Sin-S-\sum_ix_i\Bigr)+\sum_i(D-d_i)x_i.
\]
When $d_i=D$ for every $i$, the total mass therefore converges to $\Sin$, and this reduction underlies the classical proofs of competitive exclusion \cite{ArmstrongMcGehee1980,ButlerWolkowicz1985,HsuHubbellWaltman1977}. In our example $d_i\gg D$, so the last sum is far from negligible, and no such reduction is available.
\end{remark}

\begin{remark}[Relation to known global results]
The growth functions in \eqref{eq:localgrowth} fall outside the Monod family covered by Hsu \cite{Hsu1978}. In particular, $f_2''(S)=2\eta>0$ along the orbit, whereas a Monod growth function is strictly concave. Moreover, $d_i/D=1/(\eps^2\alpha_i\kappa(\eps))\to\infty$ as $\eps\to0^+$, with $\alpha_1=\alpha$ and $\alpha_2=\beta$. The construction thus illustrates the importance of the additional hypotheses in the convergence results for general growth functions \cite{DeLeenheerLiSmith2003,Li1999,WolkowiczLu1992}.
\end{remark}

\begin{remark}[Stability and quantitative questions]\label{rem:nature}
The implicit function theorem determines $\kappa(\eps)$ and $\mu(\eps)$ locally but gives no explicit upper bound on the admissible values of $\eps$. A quantitative proof, for example by interval arithmetic, could certify the periodic solutions reported in Section~\ref{sec:numerics}. A separate question is whether the same class of constant-yield models with strictly increasing growth functions and unequal removal rates admits an orbitally asymptotically stable positive periodic solution. Such a solution would give coexistence for an open set of initial conditions.
\end{remark}

\section*{Funding}
Junping Shi is partially supported by US-NSF grant OCE-2207343 and DMS-2527229, and Yixiang Wu is partially supported by US-NSF DMS-2532769 and by the Simons Foundation.

\section*{Data Availability}
    No data was used for the research described in the article.
    
\section*{Conflicts of Interest}
    There are no conflicts of interest.
    
\section*{AI Use Declaration} ChatGPT (OpenAI) was used interactively under the authors' guidance to assist in developing mathematical arguments and refining the language and exposition of the manuscript. The authors independently reviewed and verified all mathematical arguments, results, proofs, and conclusions and take full responsibility for the content of the paper.

\end{document}